# Beyond Cash: Financial Primitives from Signature-Capable Quantum Money

Fabrizio Romano Genovese[1]

[1] onetimelabs Inc.

**Abstract.** A quantum banknote that can sign exactly one message supports ledger-free payments of arbitrary amounts and simple contracts: this is the content of the one-shot-signature money of Amos et al. and of Sattath's quantum payment schemes and prudent contracts. We recast that line of work over *proper bill schemes*, quantum money parametrised by adversary class, verification model and verification budget, which also admits schemes secure only against depth-bounded adversaries, such as bills built from one-time memories, and we extend it. Our main addition is an exact treatment of *proportional* splits, which move shares of whatever a note turns out to be worth rather than fixed amounts: we give payment graphs that mix shares and amounts a least-fixed-point semantics and prove an exact conservation law for them. Shares and amounts differ when value reaches a note after it was spent: amounts send the windfall down a single remainder lineage, shares spread it pro rata. The first behaviour is what payments need; the second is what equity needs, and together they give colored coins whose dividends provably reach exactly the current holders. We also give splits under a single signature via Merkle sum trees, issuance at a peak quantum memory of one token, settlement of bills onto smart contracts, a formal treatment of provenance hiding, and Sattath's contracts restated over this framework.

## 1 Introduction

Quantum money is the oldest idea in quantum cryptography [1, 2], and the most economically ambitious. The mechanism fits in a sentence. An unknown quantum state cannot be copied [3], so value embedded in one stops behaving like data and starts behaving like a physical object: you can hand it over, but you cannot keep a copy.

It is worth being precise about what that buys, because the list is short and remarkable. A quantum banknote is peer-to-peer. It is private by default. Double spending is not detected and punished after the fact; it does not happen. There is no consensus network, no global state, no miners and nobody to ask for permission. The literature has accordingly concentrated on making that cash better: conjugate coding, hidden subspaces, lightning, group actions, knots, modular forms, semi-quantum tokens and schemes needing little quantum computation [1, 4–12]; see [13] for a survey.

Cash is not a financial system, and the missing pieces are not luxuries. A currency you cannot divide is one you can only spend in exact change. A currency you cannot deposit anywhere is one whose entire value disappears with your wallet — and a quantum wallet empties itself, given time and no maintenance. A currency that carries its history is one where everybody you pay learns where your money has been.

*Prior work this paper builds on.* Three works go beyond cash, and this paper is incremental over them. Amos et al. [14] introduce one-shot signatures, whose quantum key signs one message and self-destructs. Money is a chain of such keys, each signing the next, so it moves over classical channels. Their *budget signatures* let a key delegate to two keys whose budgets sum to its own, which makes coins divisible by amount; *threshold coins* ($k > n/2$ of $n$ keys) cannot be sent twice; and SNARKs, made zero-knowledge, are proposed to compress a coin's history and make coins indistinguishable. Coladangelo and Sattath [15] lock coins in a smart contract against a quantum-lightning serial, move the bolt off chain, and let its holder recover the coins on chain. Sattath [16] abstracts tokenized [17], semi-quantum [18] and one-shot signatures as *uncloneable signatures* and builds *quantum payment schemes* on them. An account starts at balance zero, a bank tops it up, and a payment signs a program naming the account that receives each unit of the payer's balance, so a balance is reallocated arbitrarily across accounts. Receivers verify the payment history recursively, and a graph-counting argument shows the total balance never exceeds the top-ups. Payments may reach an account after it has spent, and are forwarded by its *permanent account* rule. On top of this Sattath builds multisig, hash-locked exchange, restricted accounts, proof of reserves and colored coins, and a path for Bitcoin to issue quantum accounts by burning coins. One-shot signatures, and with them quantum lightning, now exist in the standard model [19].

An earlier version of this paper did not discuss [16] and overstated its novelty. This version is rewritten to build on it.

*Contributions.* Everything below is stated over *proper bill schemes* (Definition 5): Sattath's uncloneable signatures, with the token's liveness made explicit (consumption) and with the adversary class and verification budget as parameters. The parametrisation is the reason for the abstraction: the constructions also run over schemes secure only against depth-bounded adversaries, such as one-time-memory bills [12], and migrate unchanged to fault-tolerant ones (Section 3).

- *Splits.* An *absolute* split (Definition 7) moves amounts and sends the change to a remainder leaf. It is Sattath's unit-indexed payment, with his forwarding rule as the remainder, and the amount-splitting of budget signatures, committed to by one signature over a Merkle sum tree instead of one quantum key per node. A *proportional* split (Definition 6) moves shares of whatever the note turns out to be worth. Sattath's programs can already express shares at unit granularity (every other unit to Carol); what is new is the exact fractional semantics below and its analysis (Section 4).

- *Value.* Payment graphs mixing both kinds get a least-fixed-point semantics, and conservation (Theorem 25) holds for them; on integer amounts it corresponds to Sattath's counting argument. Under amounts a late arrival runs down one remainder lineage and nowhere else (Theorem 27); under shares it spreads pro rata (Section 5).
- *Contracts.* Sattath's contracts, restated over proper bills (Section 6). Multisig becomes a closure property of proper schemes; spending policies and claim predicates are per-edge filters that conservation survives unchanged. The two split semantics give colored coins whose dividends provably reach the current holder (Theorem 34), or the shareholders pro rata (Corollary 35).
- *Memory.* Deferred minting splits a bill while the payer holds one token, which is optimal (Theorem 36). Budget signatures and Sattath's division hold several keys at once.
- *Settlement.* Any proper bill can be deposited into a smart contract, credited at its value, soundly across any number of ledgers (Theorem 37). This generalises the recovery mechanism of [15] from lightning to proper schemes and to bills carrying a history.
- *Provenance hiding.* We formalise the zero-knowledge compression of [14] and the zero-knowledge untraceability suggested in [16], prove that conservation survives it, and separate what is buildable now from what needs recursion (Section 9).

*Other related work.* Our mint is trusted for issuance and for liveness. It is not trusted for privacy. Noise tolerance, and the economics of who gets to be the mint, are out of scope here. Okamoto and Ohta [20] divide a coin along a hierarchy the bank fixes at issuance; in this work the note signs its own split and the structure is whatever tree it signs. The growth we analyse in Section 9 has a classical ancestor too. Chaum and Pedersen [21] proved that in offline e-cash with transferable coins, a coin must grow with every transfer: offline double spending can only be caught after the fact, so the coin has to carry enough evidence to identify the cheat [22]. Quantum money on the other hand *prevents* double spending instead of detecting it, so there is no cheat to identify and no evidence to carry. Whether a Chaum–Pedersen-style lower bound applies to quantum money at all seems not to have been asked.

*AI usage.* We used AI to turn our ideas into palatable prose. The ideas and the proofs are ours.

## 2 Preliminaries

We write $\lambda$ for the security parameter, $\mathsf{negl}(\lambda)$ for a negligible function, $\|$ for concatenation and $[n] = \{1, ..., n\}$.

Everything below is parametric in a class $\mathcal{A}$ of admissible adversaries, closed under classical polynomial-time post-processing. Three classes matter. $\mathcal{A}_{\text{qpt}}$ is quantum polynomial time, the conservative choice. $\mathcal{A}_{\mathcal{D}_\nu}$ is circuits of depth at most $\nu$, where one-time memories — impossible in the ideal quantum setting [23, 24] — become available again [25]; $\mathcal{A}_{\mathrm{loc}}$ is LOCC on isolated qubits [26–28].

*Hash functions and Merkle sum trees.* Fix $H : \{0,1\}^* \to \{0,1\}^\lambda$, collision- and preimage-resistant against $\mathcal{A}$. When $\mathcal{A}$ contains quantum adversaries that means resistance against quantum attacks, which is conjectured for the SHA families [29].

Merkle sum trees [30–32] are normally presented with weights in $\mathbb{N}$. We need to commit to two numbers at once, so we introduce a slightly more general concept.

Let $(M, +, 0, \leq)$ be a commutative monoid, partially ordered so that $+$ is monotone and $0 \leq m$ for all $m$; we call such an $M$ a *weight domain* and say *weight* for an element of it. A *graded Merkle sum tree* over $\{(w_i, x_i)\}_{i \in [\ell]}$, $w_i \in M$, with *leaf tags* $\tau_i$ drawn from a finite set disjoint from $\{1\}$, is the binary tree whose $i$-th leaf is labelled $(w_i, H(\tau_i \parallel w_i \parallel x_i))$ and whose internal nodes are labelled $(w_L + w_R, H(1 \parallel w_L \parallel n_L \parallel w_R \parallel n_R))$, for $(w_L, n_L)$, $(w_R, n_R)$ the children's labels, the leading symbols separating the leaf domains from the node domain. Write $\mathsf{MST.Com}(\{(\tau_i, w_i, x_i)\}) \to (W, R)$ for the root label, so $W = \sum_i w_i$, and $\mathsf{MST.Ver}(W, R, i, \tau, w, x, \pi) \to \{0,1\}$ for verification of an *opening*: $\pi$ lists the sibling labels from leaf $i$ upwards, and the verifier recomputes each parent in turn, accepting iff it arrives exactly at $(W, R)$. Taking $M = \mathbb{N}$ and a single leaf tag 0 recovers the ordinary Merkle sum tree, and we drop $\tau$ from the notation whenever there is only one tag. In this work we will often use Merkle sum trees over the monoid $\mathbb{N}^2$ with componentwise addition and order.

**Lemma 1 (Sum-tree binding).** *Let $M$ be a weight domain and suppose $\mathcal{A}$ cannot find collisions in $H$. Then for any $(W, R)$ produced by an $\mathcal{A}$-adversary, the probability that it also produces accepted openings at pairwise distinct positions whose weights sum to some $S$ with $S \leq W$* false *is $\mathrm{negl}(\lambda)$. For $M = \mathbb{N}$: distinct opened leaves cannot sum to more than $W$.*

The sum tree is the hash analogue of the budget tree of [14], which enforces the same invariant (a node's weight is the sum of its children's) by having every internal node sign its children with its own one-shot key.

## 3 Bill Schemes

We now define quantum money abstractly, broadly enough to cover different constructions already in the literature.

**Definition 2 (Bill scheme).** *A* bill scheme *for adversary class $\mathcal{A}$ with verification budget $\Gamma \in \mathbb{N} \cup \{\infty\}$ is a tuple $\Pi = (\mathsf{Setup}, \mathsf{Mint}, \mathsf{VerCl}, \mathsf{VerTok})$, where $\mathsf{Setup}(1^\lambda) \to (\mathrm{msk}, \mathrm{mpk})$ generates the mint's keys; $\mathsf{Mint}(\mathrm{msk}, v) \to \mathfrak{B} = (B, |B\rangle)$ mints a* bill *of face value $v \in \mathbb{N}$ as* classical note data *$B$, which determines $v$, and a* quantum token *$|B\rangle$; $\mathsf{VerCl}(\mathrm{mpk}, B) \to \{0,1\}$ checks note data alone, publicly and without limit; $\mathsf{VerTok}(\mathrm{msk}, \mathrm{mpk}, B, |B\rangle) \to (\{0,1\}, |B'\rangle)$ checks the token, returning a possibly disturbed one.* Correctness*: for a fresh bill, $\mathsf{VerCl}$ and $\Gamma$ successive applications of $\mathsf{VerTok}$ all accept except with probability $\mathrm{negl}(\lambda)$; a bill is* live *if it passes both.*

Call $\Pi$ *publicly verifiable* if $\mathsf{VerTok}$ needs only $\mathrm{mpk}$ (e.g. [12]), and *privately verifiable* if it needs $\mathrm{msk}$ (e.g. [1]). The distinction decides whether you can accept a note from a stranger without phoning the bank.

The budget $\Gamma$ is $\infty$ for schemes like [5, 6], and finite whenever checking a note irreversibly eats part of it: Wiesner's conjugate-coded qubits, where $\Gamma$ is effectively bounded by [33], or the one-time memories of [12], which are burned by being read. A finite budget means that verifying your money cannot be repeated indefinitely.

**Definition 3 (Unforgeability).** $\Pi$ *is* unforgeable *against $\mathcal{A}$ if for every $\mathcal{B} \in \mathcal{A}$ with adaptive access to an honest mint the following holds except with probability $\mathrm{negl}(\lambda)$: for every note datum $B$, the number of* simultaneously live *registers with note data $B$ that $\mathcal{B}$ outputs is at most the number of bills with note data $B$ it received, and zero if $B$ was never minted. Simultaneous liveness is adjudicated by a referee applying $\mathsf{VerCl}$ to each output's note data and $\mathsf{VerTok}$ once to each register, in a fixed order; all checks must accept.*

Restricted to distinct note data this is the usual counterfeiting game: $k$ bills in, $k + 1$ out [5], which schemes defeat via no-cloning. Counting registers *per note datum* gives us the converse: two live registers for a datum received once already violate Definition 3, and it follows that unforgeable bills cannot be cloned.

Bills transfer by copying $B$ and moving $|B\rangle$, physically or by teleportation [34]. In teleportation, the sender's register is destroyed in creating the receiver's, so transfer moves liveness without infringing Definition 3.

Some mints can print a note's paperwork before making its qubits. This is the capability we will need in Section 7.

**Definition 4 (Separable minting).** $\Pi$ *has* separable minting *if $\mathsf{Mint}$ factors as $\mathsf{Mint}_{\mathrm{cl}}(\mathrm{msk}, v) \to (B, \mathrm{aux})$, touching no quantum register, followed by $\mathsf{Mint}_{\mathrm{q}}(\mathrm{msk}, \mathrm{aux}) \to |B\rangle$, with the pair distributed identically to $\mathsf{Mint}(\mathrm{msk}, v)$.*

Finally, we introduce the property that a quantum bill can be used to sign *exactly one* message. This will be heavily used throughout the paper.

**Definition 5 (Proper bill scheme).** *A bill scheme is* proper *if it also provides $\mathsf{Sign}(B, |B\rangle, m) \to \sigma$ and $\mathsf{SigVer}(\mathrm{mpk}, B, m, \sigma) \to \{0, 1\}$ such that, for every $\mathcal{B} \in \mathcal{A}$ with adaptive access to an honest mint:* (one-time correctness) *for a live bill $\mathsf{SigVer}(\mathrm{mpk}, B, m, \mathsf{Sign}(B, |B\rangle, m)) = 1$ except with probability $\mathrm{negl}(\lambda)$;* ($1 \to 2$ unforgeability) *$\mathcal{B}$ outputs a minted $B$ with pairs $(m_0, \sigma_0)$, $(m_1, \sigma_1)$, $m_0 \neq m_1$, both accepted under $B$, only with probability $\mathrm{negl}(\lambda)$; and* (consumption) *it outputs a minted $B$, an accepted pair $(m, \sigma)$ under $B$,* and *a register live for $B$, only with probability $\mathrm{negl}(\lambda)$.*

$1 \to 2$ unforgeability is the unforgeability of uncloneable signatures in [16], restricted to minted keys. Consumption is what we add: it ties the signature to the token a recipient checks.

Consumption usually comes for free: wherever a live register can always produce one more accepted signature, an adversary holding both an accepted $(m_0, \sigma_0)$ and a live register signs some $m_1 \neq m_0$ with the register and breaks $1 \to 2$ unforgeability. It fails only where $\mathsf{Sign}$ need not touch the register $\mathsf{VerTok}$ tests, and there consumption must be argued per scheme. One further, purely classical property keeps value from being conjured out of thin air: call $\Pi$ *issuance-binding* if no $\mathcal{B} \in \mathcal{A}$ outputs note data $B$ with $\mathsf{VerCl}(\mathrm{mpk}, B) = 1$ that the mint never issued, except with probability $\mathrm{negl}(\lambda)$. Every scheme below already has this, or acquires it by folding into $\mathsf{VerCl}$ a post-quantum (e.g. hash-based [35, 36]) mint signature on $B$, which is how [14] and [16] certify keys.

*Dictionary.* In the terms of [16]: an *account* is note data $B$ with zero face value, which we call a *carrier*; the *quantum signing key* is the token $|B\rangle$; a *top-up* corresponds to minting a bill of face value 1 that pays into the account; a *payment witness* is a split certificate (Section 4) together with the ancestry it depends on; *Balance* is turnover (Definition 13), which is value (Definition 16) at an unspent note; and his *ForgePayment* game corresponds to Theorem 25, which counts the adversary's live bills where Sattath counts the balances of honest accounts.

Table 1 classifies schemes from the cited constructions. Tokenized [17], semi-quantum [18] and one-shot [14, 19] signatures are $1 \to 2$ unforgeable by definition. Tokenized signatures define a token test but no consumption property, one-shot signatures define neither, and [16] omits the token test, so consumption must be checked per construction; [12] signs by opening a bill's one-time memories at positions fixed by $H(m)$, as in Lamport's scheme [35]. Lightning's Lamport-style bolt-to-signature [15] lets a holder sign twice with the bolts it has not spent, so it is not $1 \to 2$ unforgeable against the holder. Quantum coins [37] are identical states, so nothing binds a message to a coin.

## 4 Splits

Cash you cannot make change for is barely cash; when a scheme is proper, Merkle sum trees let one bill's value be split, exactly and verifiably, across several others. The main intuition here is that we can use a bill to *sign* the classical data attached to *other* bills, and treat this as transfer of value, as in [14, 16].

From here on $\Pi$ is proper, unforgeable and issuance-binding against $\mathcal{A}$, and $\mathsf{Mint}$ puts a fresh $\lambda$-bit serial in $B$, so minted note data are distinct except with probability $\mathrm{negl}(\lambda)$. Bills have face value $v(B) \geq 0$, determined by $B$; we call one with $v(B) = 0$ a *carrier*, worth only what is signed over to it. Values and weights are integers, in an indivisible base unit, as it is for Bitcoin [38].

A sum tree can commit to *shares* or to *amounts*. A share-carrying certificate is a will: “half of whatever I leave goes to Carol.” An amount-carrying certificate is a cheque: “5 to Carol.”

**Table 1.** Which schemes can carry the constructions of this paper. $^\dagger$ [15] lets a holder sign twice. $^*$ $1 \to 2$ unforgeable by definition; consumption to be checked per construction. $^\ddagger$ The oracle-model proof of [14] is flawed [19]; [19] gives a standard-model construction.

| Scheme | Public | Proper | Sep. | $\Gamma$ | Assumption |
|---|:---:|:---:|:---:|:---:|---|
| Wiesner [1] | no | no | yes | bound [33] | none |
| Quantum coins [37] | no | no | yes | $\infty$ | none |
| Knots, forms, subspaces [5, 8, 9] | yes | unknown | yes | $\infty$ | varied |
| Quantum lightning [6] | yes | unknown$^\dagger$ | no | $\infty$ | multi-collision res. |
| Tokenized sigs. [17] | yes | yes$^*$ | yes | $\infty$ | obfuscation |
| One-shot sigs. [14]$^\ddagger$ | yes | yes$^*$ | n/a | $\infty$ | iO + LWE |
| Semi-quantum [18] | yes | yes$^*$ | yes | $\infty$ | LWE + iO |
| OTM bills [12] | yes | yes | yes | finite | one-time memories |

**Definition 6 (Proportional split certificate).** *Let $\{(w_i, B_i)\}_{i\in[\ell]}$ be note data weighted by $w_i \in \mathbb{N}$ and $(W, R) \leftarrow \mathsf{MST.Com}(\{(w_i, B_i)\})$. A* split *of a bill $(B, |B\rangle)$ is $\sigma \leftarrow \mathsf{Sign}\big(B, |B\rangle, t_{\mathrm{split}} \,\|\, W \,\|\, R \,\|\, \mathrm{aux}\big)$, with $t_{\mathrm{split}}$ a fixed tag and $\mathrm{aux}$ an arbitrary string. The holder of $B_i$ receives $c_i = (B, \sigma, W, R, \mathrm{aux}, i, w_i, \pi_i)$,* valid for target *$B_i$ if $\mathsf{VerCl}$ accepts $B$, $\mathsf{SigVer}$ accepts $\sigma$ on $t_{\mathrm{split}} \,\|\, W \,\|\, R \,\|\, \mathrm{aux}$ under $B$, and $\mathsf{MST.Ver}(W, R, i, w_i, B_i, \pi_i) = 1$.*

**Definition 7 (Absolute split certificate).** *Work in the weight domain $\mathbb{N}^2$ with two leaf tags, $\tau_{\mathrm{fix}}$ and $\tau_{\mathrm{rem}}$. Let $\{(w_i, B_i)\}_{i\in[\ell-1]}$ be note data with* amounts *$a_i \in \mathbb{N}$ and optionally one further note datum $B_{\mathrm{rem}}$. Form the graded sum tree with* fixed leaves *$(\tau_{\mathrm{fix}}, (a_i, 0), B_i)$ and, if $B_{\mathrm{rem}}$ is present, one* remainder leaf *$(\tau_{\mathrm{rem}}, (0, 1), B_{\mathrm{rem}})$, and let $((W, \rho), R)$ be its root label, so that $W = \sum_i a_i$ and $\rho \in \{0, 1\}$ counts the remainder leaves. An* absolute split *of a bill $(B, |B\rangle)$ is $\sigma \leftarrow \mathsf{Sign}(B, |B\rangle,\ t_{\mathrm{abs}} \,\|\, W \,\|\, \rho \,\|\, R \,\|\, \mathrm{aux})$, with $t_{\mathrm{abs}}$ a fixed tag distinct from $t_{\mathrm{split}}$. The holder of a target receives $c_i = (B, \sigma, W, \rho, R, \mathrm{aux}, i, \tau_i, w_i, \pi_i)$,* valid for target *$B_i$ if $\rho \leq 1$, $\mathsf{VerCl}$ accepts $B$, $\mathsf{SigVer}$ accepts $\sigma$ on $t_{\mathrm{abs}} \,\|\, W \,\|\, \rho \,\|\, R \,\|\, \mathrm{aux}$ under $B$, and $\mathsf{MST.Ver}((W, \rho), R, i, \tau_i, w_i, B_i, \pi_i) = 1$.*

Notice how a plain Merkle tree would be unsound here, as each recipient sees only its own path. So a signer can build one root carrying leaves $(W, B_1)$ and $(W, B_2)$; both openings verify, neither recipient can see the other, and the supply has just doubled.

An absolute split is Sattath's payment [16] in compressed form: his signed program sends the $t$-th unit of the payer's balance to a named account, and his *permanent account* sends every unit beyond the listed ones to a forwarding account, which is our remainder leaf. The sum tree replaces the program, so a recipient learns only its own leaf, and one opening of size $O(\lambda \log \ell)$ certifies, by Lemma 1, that all fixed amounts together are at most $W$ and that there is at most one remainder leaf. A proportional leaf has the effect of a periodic output program in [16] (every other unit to Carol) up to rounding; we treat shares exactly and analyse them. The string $\mathrm{aux}$ is ignored by value; it is Sattath's auxiliary field, used in Section 6.

Consumption is what makes a split a handover rather than a promise: producing $\sigma$ kills the bill that signed, and the value is at the targets. Importantly, no quantum state was transported. Qubit transport is still by a wide margin the hardest thing to build in practice, and here it is confined to the moments a token physically changes hands. Everything else is classical data and hashes.

Taking $\ell = 1$ and $w_1 = W$ in a proportional split hands all of $B$'s value to $B_1$; chains of those are the blockchain-less currency of [14], and iterating general splits gives you a network instead of a chain.

Proportional certificates move *shares*, so they can be signed by someone who has no idea what fed the note they are spending. That is a genuine feature, but it also has its drawbacks. Suppose $B$ is worth 10. Its owner pays Carol 5 and sends the other 5 to a carrier $B_c$ of their own. Each edge carries weight 5 under root weight $W = 10$: one half each. As certificates have no timestamps, nothing in the definition forbids one arriving late, as Sattath's permanent accounts anticipate. So suppose a further certificate worth 100 lands on $B$, long after $B$ signed and long after everyone involved considered the matter closed. $B$'s edges still read

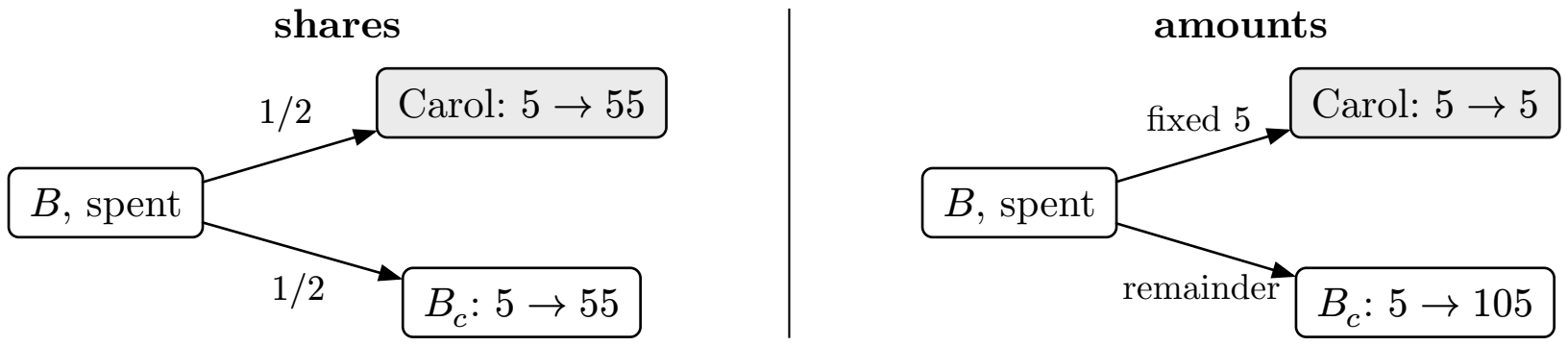

**Fig. 1.** One payment, written as shares and as amounts, before and after a late certificate worth 100 lands on the already-spent $B$ (originally worth 10). Under shares both edges read $1/2$, and Carol, shaded, takes half of a windfall she was never meant to see. Under amounts her leaf is fixed at 5 and the whole 100 follows the remainder edge to the owner's carrier $B_c$. Both readings conserve value. Only one of them pays the right person.

“one half each.” Carol gets 50 more. The owner meant to pay her 5 and has paid her 55. This is represented in Fig. 1.

This is not a break of the cryptography, as no value is created out of thin air, but it complicates accounting. (Section 6 uses exactly this behaviour on purpose.) It is also not confined to the note in question: everyone downstream of a note that receives money is exposed to it. Absolute splits on the other hand commit to amounts instead of shares, and to name, inside the tree, the one leaf that absorbs whatever is left over.

In absolute splits, we use the monoid $\mathbb{N}^2$ to also count the number of remainder leaves, and we require $\rho \leq 1$. Otherwise, a payer could build a root with two change leaves, hand one to each of two payees, both openings would verify, and the note would pay its surplus out twice. Notice that a payer is allowed to leave the remainder leaf out ($\rho = 0$), which means “pay these amounts and burn the rest.” It is the only case where an absolute split is not exactly conservative. Destroying your own money is allowed.

**Lemma 8 (Kind determinacy).** *Let $\Pi$ be proper. Except with probability $\mathrm{negl}(\lambda)$, no $\mathcal{B} \in \mathcal{A}$ outputs a minted note datum $B$ together with an accepted proportional split signature and an accepted absolute split signature under $B$, nor two accepted split signatures of the same kind on different messages.*

So every spent note is bound to one *kind* — proportional or absolute — and one root, and nobody gets to choose after the fact which way their signature is read. Both kinds of split can now go in the same graph.

# 5 Provenance Graphs and Value

**Definition 9 (Provenance graph).** *Fix $\Pi$. A* provenance graph *is a finite directed multigraph $G$ whose vertices are distinct note data and whose edges $e : B \to B'$ carry certificates $c_e$ as in Definition 6 or Definition 7. A vertex is* spent *if it has outgoing edges and* unspent *otherwise. A graph is* well-formed *if it meets the following conditions:*

- *Every vertex passes* $\mathsf{VerCl}$*;*
- *Every edge's certificate is valid for its target;*
- *All edges leaving a vertex carry one and the same split signature, so a spent vertex has exactly one kind (hence we may call the vertex* proportional *or* absolute*) and exactly one root.*
- *No edges leaving the same vertex open the same leaf. Two different leaves may still name the same target, so parallel edges are allowed and a vertex may pay one recipient more than once.*

From here on, statements about a given $G$ assume the conclusion of Lemma 1 at every vertex: at most $W$ in weight, and at most one remainder leaf, is opened under any root. For graphs output by an $\mathcal{A}$-adversary this fails only with probability $\mathsf{negl}(\lambda)$, and the security statements account for it.

Every clause in the definition above is local, and nothing mentions time. So certificates can arrive late without invalidating anything (Lemma 23). The out-edges of a vertex are in bijection with the opened leaf positions of its root, and we name an edge by the leaf it opens: $e$ is *proportional* when its payer is, and, when its payer is absolute, $e$ is a *fixed leaf* or a *remainder leaf* according as the leaf its certificate opens carries the tag $\tau_{\text{fix}}$ or $\tau_{\text{rem}}$. Likewise $a_e$, $w_e$ denote that leaf's amount and weight.

We now want to measure the value transported around the graph. To this end, we map each edge to a payout function.

**Definition 10 (Payout functions).** *Let $G$ be well-formed and $e : B \to B'$ an edge. Set:*

$$
\begin{aligned}
\pi_e(t) = (w_e/W_B) \cdot t &\quad \text{for a proportional leaf with weight } w_e \text{ and root weight } W_B, \\
\pi_e(t) = a_e \cdot \min(1, t/W_B) &\quad \text{for a fixed leaf of amount } a_e, \\
\pi_e(t) = (t - W_B)^+ &\quad \text{for the remainder leaf,}
\end{aligned}
\tag{1}
$$

*with the convention $\pi_e(t) = 0$ whenever $W_B = 0$ and with $0 \cdot \infty = 0$. Throughout, $(x)^+ = \max(x, 0)$. Write $\text{out}_B(t) = \sum_{e:B\to\cdot} \pi_e(t)$ for the total paid out by $B$, and $\text{out}_B = 0$ for $B$ unspent.*

The clamp $\min(1, t/W_B)$ is what happens when a cheque is written against an account that cannot cover it: everyone gets paid pro rata and there is no change. We forbid that case in Section 5.1. We define it anyway, because value has to be defined on *every* well-formed graph and not only on the well-behaved ones.

**Lemma 11 (Out is at most in).** *Let $G$ be well-formed and suppose the conclusion of Lemma 1 holds at every vertex. Then $\text{out}_B(t) \leq t$ for every vertex $B$ and every $t \in [0, \infty]$. If $B$ is absolute with a remainder leaf, $\text{out}_B(t) = t$.*

**Definition 12 ($[0, \infty]^G$).** *Let $G$ be well-formed, with face values $v = (v(B))_{B \in G}$. Write $[0, \infty]^G$ for the set of functions $G \to [0, \infty]$ assigning an extended non-negative real to each vertex of $G$. $[0, \infty]^G$ is ordered componentwise — $x \leq y$ iff $x(B) \leq y(B)$ at every vertex — and it is a complete lattice with least element the all-zero assignment, which we simply denote with $0$.*

**Definition 13 (Turnover).** *Define $F : [0, \infty]^G \to [0, \infty]^G$ by*

$$
F(x)(B') = v(B') + \sum_{e:B\to B'} \pi_e(x(B)), \tag{2}
$$

*the sum running over all edges of $G$ with target $B'$. The* turnover vector *of $G$ is*

$$\mathsf{turn}_G = \operatorname{lfp} F = \sup_{k \geq 0} F^k(0), \tag{3}$$

*and* $\mathsf{turn}_G(B)$ *is the* turnover *of the note* $B$.

In the Definition above, $F^k(0)(B)$ is what has reached $B$ after $k$ rounds of settlement: take every certificate's instructions, propagate them one step, do that $k$ times. $\mathsf{turn}_G$ is what you get by letting those instructions run for ever, and it counts a unit of face value once for every time that unit passes through $B$. Turnover is throughput, not a balance. The two coincide exactly where nothing has ever been paid out, which is the only place we will use it.

**Lemma 14 (The turnover vector exists).** *Each $\pi_e$ is non-decreasing and continuous, hence so is $F$, which therefore has a least fixed point, reached as the supremum of the increasing chain $0 \leq F(0) \leq F^2(0) \leq \ldots$. Each iterate $F^k(0)$ is finite at every vertex.*

Notice that turnover can be infinite. For example, give $A$ face value 1 and a proportional split whose single leaf carries the full root weight back to $A$ itself. Then $F(x)(A) = 1 + x(A)$, the chain is $0, 1, 2, \ldots$, and $\mathsf{turn}_G(A) = \infty$: one unit going round a loop, counted on every lap. The same happens around any cycle whose edges return their payer's worth in full: proportional leaves of full weight, or remainder leaves, both give $\pi_e(t) = t$. Fixed leaves never do, since $\pi_e(t) = a_e \min(1, t/W_B)$ is capped at $a_e$ however rich the payer gets; a cheque written round a loop still converges.

Finite turnover inflates by the same mechanism. Let $A$ have face value 1 and split proportionally, its single leaf carrying the whole root weight to $B$; let $B$ split proportionally too, paying $w_2$ back to $A$ and $w_1$ onward to an unspent $C$, with $W_B = w_1 + w_2$ and $v(B) = v(C) = 0$. One lap of the cycle is two applications of $F$, so

$$
\begin{aligned}
F(x)(A) &= 1 + \frac{w_2}{W_B} \cdot x(B), & F^{2k}(0)(A) &= \frac{\left(1 - \left(\frac{w_2}{W_B}\right)^k\right)}{\frac{w_1}{W_B}} \\
F(x)(B) &= x(A), & F^{2k}(0)(B) &= \frac{\left(1 - \left(\frac{w_2}{W_B}\right)^k\right)}{\frac{w_1}{W_B}} \\
F(x)(C) &= \frac{w_1}{W_B} \cdot x(B), & F^{2k}(0)(C) &= 1 - \left(\frac{w_2}{W_B}\right)^{k-1}
\end{aligned}
\tag{4}
$$

Taking limits, the turnovers are $\mathsf{turn}_G(A) = \frac{W_B}{w_1}$, $\mathsf{turn}_G(B) = \frac{W_B}{w_1}$ and $\mathsf{turn}_G(C) = 1$. The two spent notes run up an arbitrarily large turnover. The unspent note climbs towards the face value that entered the graph and never gets past it, however many laps run. Push $w_1$ towards 0 and $A$'s turnover diverges as before, while $\mathsf{turn}_G(C) = 1$ throughout; at $w_1 = 0$ there is no $C$ left to pay at all.

Nothing in Definition 9 forbids any of this, and it would do no good to try. You cannot impose an acyclicity condition on a payment system: whoever holds a note is free to pay someone who eventually pays them back, and there is no vantage point from which that can be forbidden. Sattath's graph argument [16] does not forbid them either.

So the thing to prove is not that turnover stays finite, but that it never inflates at a note someone can still spend.

**Lemma 15 (The frontier is bounded).** *Let $G$ be well-formed, suppose the conclusion of Lemma 1 holds at every vertex. Then*

$$\sum_{\substack{B \in G \\ \text{unspent}}} \mathsf{turn}_G(B) \leq \sum_{B \in G} v(B). \tag{5}$$

*In particular $\mathsf{turn}_G(B) < \infty$ at every unspent vertex.*

The bound holds at every finite stage of the iteration and passes to the limit monotonically. Cycles are never mentioned. Nothing has to converge. This is the argument that does the work, and it licenses the definition we actually want. It is the summation argument of Sattath's counting lemma [16] run on flows rather than edge counts: summing $F$ over all vertices regroups each edge from its target to its source, and Lemma 11 bounds what each source passes on.

**Definition 16 (Value).** *Let $G$ be well-formed. The* value *of a note $B$ is defined only for $B$* unspent *in $G$, and is its turnover $\mathsf{turn}_G(B)$, finite by Lemma 15.*

In this framework, a spent note has no value, as by signing a split it has paid itself away. Asking what it is worth is asking for the balance of a closed account. What it still has is a turnover, the record of everything that ever went through it, which is what Definition 13 can supply. As a provenance graph has no clock, *how much is here now* is not a meaningful question; *how much has come through here* is. On the frontier the two questions have the same answer, because nothing has gone out, and the frontier is the only place anyone reads a number.

An infinite turnover upstream therefore costs nothing at all. A vertex can be worth $\infty$ and still have unspent descendants, provided the route down to them crosses a fixed leaf that pays its amount and stops; those descendants have finite *value* by Lemma 15.

One big downside of our definition of turnover is that it works in the limit. In computing $\mathsf{turn}_{G(B)}$ for an arbitrary $B$ we must often be content with just an approximate computation. The monotonicity of $F^k$ in $k$ of Lemma 14 means that the bigger $k$ the better the result, but especially in the case of unspent bills, this means leaving some of the bill value on the table. Unsurprisingly, things simplify a lot if we assume $G$ is a directed acyclic graph.

**Corollary 17 (The turnover vector is finite for DAGs).** *Suppose that $G$ is well-formed, and furthermore acyclic. For each vertex $B$, let $h(B)$ be the length of the longest directed path ending at $B$. Then*

$$\mathsf{turn}_G(B) = F^{h(B)+1}(0)(B), \tag{6}$$

*and $\mathsf{turn}_G$ is finite at every vertex.*

As we already said, we cannot impose acyclicity. But if we are handed over an acyclic graph, at least we can compute things more easily. In general, a good policy for a payer could be to refuse to pay a bill $B$ if this results in a cyclic graph. For example, suppose that Alice has a bill $B_A$ and wants to pay Bob by signing his bill $B_B$. Alice has access to the provenance graph $G$ of $B_A$, and can readily check if a split certificate $c : B_A \to B_B$ would make $G \cup \{c\}$ cyclic. She has several available options, the last two of which keep the graph acyclic:

- Emit $c$ anyway;
- Ask Bob to provide another bill to sign;
- Checkpoint $B_A$ before payment (Section 8).

However, notice that even assuming such good payment policies does not completely prevent cycles from forming. In the example above, suppose that $c$ does not make $G \cup \{c\}$ cyclic. Still, Bob has no knowledge of $G$ until Alice's transaction is settled, and he could emit another certificate $c_B : B_B \to B_C$ *before* receiving the certificate $c$, such that $G \cup \{c, c_B\}$ is cyclic. This circumstance cannot be completely excluded in any setting where concurrent payments take place.

## 5.1 Funded Graphs

Definition 10 had to say what an absolute split does when the note it is drawn on turns out to be worth less than the total it promises, and what it says is the clamp: everyone is paid pro rata and there is no change. That is a bounced cheque, and it dismantles the one property absolute splits exist to provide. Carol holds a certificate reading 5; under the clamp what she actually collects depends on what fed her payer, which is precisely the fact she was never supposed to have to learn. This justifies the following definition.

**Definition 18 (Funded graph, and ProvVer).** *Fix* $\Pi$. *A well-formed $G$ is* funded *if $\mathsf{turn}_G(B) \geq W_B$ at every absolute vertex $B$. We set $\mathsf{ProvVer}(\mathrm{mpk}, G) = 1$ iff $G$ is well-formed and funded.*

Once no cheque can bounce, the clamps in Definition 10 become inert, and each edge $e$ carries a fixed share of whatever its payer turns out to be worth. So we can set

$$\alpha_e = \begin{cases} w_e/W_B & e \text{ proportional} \\ 0 & e \text{ a fixed leaf} \\ 1 & e \text{ a remainder leaf} \end{cases} \tag{7}$$

and call $e$ *open* if $\alpha_e > 0$, *closed* otherwise. Read the coefficients as the *derivatives* of the functions $\pi_e$ of Definition 10: $\alpha_e$ is the fraction of any *further* inflow at $B$ that $e$ passes on. In particular, in a funded graph $\pi_e(t) = a_e \cdot \min(1, t/W_B) = a_e$, hence a fixed leaf is never open, as it passes value only once.

**Definition 19 (Matrix of marginal coefficients).** *Let $G$ be funded. Define the matrix $M$, the* matrix of marginal coefficients *of $G$, by indexing its rows and columns by the vertexes of $G$, and by setting $M_{B,B'} = \sum_{e:B \to B'} \alpha_e$.*

**Definition 20 (Reach of $G$).** *Write $\mathrm{Reach}_G$ for the set of vertices from which some unspent vertex is reachable along a directed path of open edges, empty path included. Equivalently: delete from $G$ every edge with $\alpha_e = 0$, and take the vertices that can still reach the unspent vertexes in what is left, unspent vertexes themselves included.*

**Proposition 21 (Funded graphs are affine).** *Let $G$ be funded. Then $\mathsf{turn}_G$ solves the affine system*

$$\mathsf{turn} = c + M^{\mathsf{T}}\ \mathsf{turn}, \quad c(B') = v(B') + \sum_{e:B \to B' \text{ fixed}} a_e - \sum_{e:B \to B' \text{ remainder}} W_B. \tag{8}$$

*Where $M$ is the matrix of marginal coefficients of $G$. Restrict $M$ to $\mathrm{Reach}_G$. Every row sums to at most $1$, and to $0$ at an unspent vertex; for $n = |\mathrm{Reach}_G|$ every row of $M^n$ sums to strictly less than $1$. Hence $M^k \to 0$, the matrix $I - M^{\mathsf{T}}$ is invertible on $\mathrm{Reach}_G$, and the self-loop coefficient satisfies $M_{B,B} < 1$ there. In particular the turnovers are finite on $\mathrm{Reach}_G$, where $\mathsf{turn}_G$ is the unique solution of the system.*

**Corollary 22 (Affinity for DAGs).** *Suppose $G$ is well funded and moreover direct acyclic. Then the system of Proposition 21 is solvable on all $G$, not just on $\mathrm{Reach}_G$.*

Proposition 21 says that on a funded graph the cheque semantics are exact. A payee holding a fixed leaf of amount $a_e$ receives $a_e$, with no reference to what the payer turned out to be worth, before or afterwards. This means that the recipient reads the amount off the certificate and does not have to assemble the graph at all.

This is a practically useful property, and we want to establish under which conditions fundedness survives new certificates arriving.

**Lemma 23 (Late arrival).** *Let $G$ be well-formed and $c$ a certificate valid for a target $B_0 \in G$, drawn on a vertex $B_A$ whose out-edges in $G \cup \{c\}$ still all carry one signature at pairwise distinct positions. Then $G \cup \{c\}$ is well-formed, whether or not $B_0$ is spent in $G$ and whether or not any token for $B_0$ is still live, and $\mathsf{turn}_{G \cup \{c\}} \geq \mathsf{turn}_G$ pointwise. Suppose moreover that $G$ is funded and that $\mathsf{turn}_{G \cup \{c\}}(B_A) \geq W_{B_A}$ in case $c$ opens an absolute leaf at a $B_A$ unspent in $G$. Then $G \cup \{c\}$ is funded and $\mathsf{ProvVer}(\mathrm{mpk}, G \cup \{c\}) = 1$.*

**Corollary 24 (Proportional splits are monotone on fundedness).** *In the conditions of Lemma 23, if $c$ opens a proportional leaf and $G$ is funded, then $G \cup \{c\}$ is funded as well.*

What Lemma 23 says is that no certificate arriving *at* a vertex can ever break a graph. Nevertheless, a new vertex can still overdraw itself with impunity. This is the first clause of $\mathsf{ProvVer}$ that reads a vertex's whole ancestry instead of a bounded neighbourhood, because $\mathsf{turn}_G(B)$ sums over every walk into $B$.

The genuine downside here is that $\mathsf{ProvVer}$ stops being a streaming check. “Is this well-formed” and “what is it worth” are the same question, so a recipient can no longer check a certificate's syntax on arrival and assemble the history at leisure. That is a real operational cost and we are not going to pretend otherwise. The exception is the one noted above: under an absolute split the amount is written on the certificate, so the payee knows what they are owed before checking anything at all.

## 5.2 Conservation

The following theorem proves that provenance graphs do not create money out of thin air. Unsurprisingly, this is the most fundamental property for any payment system to have. All the arithmetic is in Lemma 15 and what is left is bookkeeping about which assumption closes which hole.

**Theorem 25 (Conservation).** *Fix $\Pi$ and let $\mathcal{B} \in \mathcal{A}$ interact with an honest mint issuing bills of total face value $V$. Except with probability $\mathrm{negl}(\lambda)$, whenever $\mathcal{B}$ outputs a graph $G$ with $\mathsf{ProvVer}(\mathrm{mpk}, G) = 1$ and simultaneously live bills $\mathfrak{B}_1, ..., \mathfrak{B}_n$ with note data in $G$:* (i) *$\sum_{B \text{ unspent}} \mathsf{turn}_G(B) \leq V$; and* (ii) *$B_1, ..., B_n$ are pairwise distinct and unspent, hence*

*$\sum_j \mathsf{turn}_G(B_j) \leq V$. This holds whether the splits in $G$ are all proportional, all absolute, or mixed.*

On graphs of absolute splits with integer amounts this corresponds to the unforgeability of Sattath's payment schemes [16], with live bills in place of honest accounts.

**Corollary 26 (Pure graphs).** *Theorem 25 holds in particular when every split in $G$ is proportional, and when every split in $G$ is absolute.*

Notice how, in proving Theorem 25, nothing whatsoever is used about the money scheme underneath, as long as the properties required in the opening of Section 4 hold. This is what crypto-agility looks like when you write it out: if quantum lightning falls to a multi-collision attack tomorrow, the four proofs above are unaffected and the replacement scheme drops in.

So we established that splitting never inflates the supply. What it does instead is accrete certificates. A bill's history runs to $O(E \cdot (|\sigma| + \lambda \log \ell))$ bits for $E$ edges among its ancestors, linear in the number of payments that fed it, as Sattath observes for his witnesses; $E$ is unbounded, and the value sits at the unspent leaves of a public history that travels with the note — Bitcoin's unspent-output model [38] without the ledger, and without anyone to prune it. Two problems, then: the history *grows*, and it is *traceable*. Section 8 and Section 9 deal with them in that order.

### 5.3 Absolute Splits Do Not Leak

Recall from Lemma 23 that a certificate can land on a note spent long ago, and that its value flows onward through whatever edges that note signed. The only question is where it ends up, and the honest way to ask it is: who profits from a late arrival?

**Theorem 27 (Leak-freeness).** *Let $G$ be funded, let $c : B_A \to B_0$ be a certificate as in Lemma 23 — including its funding hypothesis at $B_A$, so that $G' = G \cup \{c\}$ is funded — and write $u = \pi_c(\mathsf{turn}_{G'}(B_A))$ for the amount $c$ delivers to $B_0$ in $G'$. Suppose $u$ is finite. Then, at every $B \in \mathrm{Reach}_G$,*

$$\mathsf{turn}_{G'}(B) - \mathsf{turn}_G(B) = u \cdot \sum_{p:B_0 \rightsquigarrow B} \prod_{e \in p} \alpha_e, \tag{9}$$

*the sum running over directed walks $p$ from $B_0$ to $B$* in *$G$, the empty walk included with product $1$. In particular, if every walk in $G$ from $B_0$ to $B$ crosses at least one fixed leaf, then $\mathsf{turn}_{G'}(B) = \mathsf{turn}_G(B)$.*

This is where the plumbing reading of Section 5.1 pays off. A fixed leaf is a closed valve: it was promised an amount, it has been paid that amount, nothing that arrives later gets through, and adding fixed leaves is well behaved: indeed, if $c$ opens a fixed leaf then $u = a_c$ whatever $\mathsf{turn}_{G'}(B_A)$ may be, and Theorem 27 applies.

A remainder leaf on the other hand is an open pipe carrying whatever is left over. So in a graph of absolute splits, a late arrival at $B_0$ runs down $B_0$'s *remainder lineage* and nowhere else.

**Corollary 28 (No proportional leak).** *Take the example of Fig. 1, but with the owner paying Carol by an absolute split: a fixed leaf of amount $5$ for Carol and a remainder leaf* *for the carrier $B_c$, so $W = 5$. Before the late certificate, $\mathsf{turn}(B) = 10$, $\mathsf{turn}(\text{Carol}) = 5$, $\mathsf{turn}(B_c) = 5$. After a certificate worth $100$ lands on $B$: $\mathsf{turn}(B) = 110$, $\mathsf{turn}(\text{Carol}) = 5$, $\mathsf{turn}(B_c) = 105$. Carol receives what she was promised and the windfall goes to the owner. The unspent total is $110$, matching the face value that entered.*

To summarise, absolute and proportional splits offer different tradeoffs. The latter can be signed by a payer who has no idea what their own note is worth; the former cannot. The former pay a determinate amount and keep the change; the latter cannot. Neither subsumes the other, so a system that wants both properties has to ship both primitives, and Theorem 25 covers graphs that mix them freely.

## 6 Contracts

Sattath [16] builds contracts from four features: accounts with several keys combined by a monotone interpreter, and, in the signed payment, an output program naming each unit's recipient, an output-verify script the receiver must satisfy, and an auxiliary field. The output program is our split tree (Section 4). We restate each over proper bills. Two of them become per-edge filters, which conservation survives unchanged (Lemma 31); multisig becomes a closure property of proper schemes (Proposition 30).

### 6.1 Multisig

**Definition 29 (Intersecting compound).** *Let $\mathcal{F}$ be an* intersecting family *over $[n]$: $S \cap S' \neq \varnothing$ for all $S, S' \in \mathcal{F}$. The compound scheme $\Pi^{\mathcal{F}}$ mints $n$ bills $(B^j, |B^j\rangle)$ of $\Pi$ of face value $0$ and has the mint sign $B = (B^1, ..., B^n, \mathcal{F}, v)$ into its note data; the token is $|B^1\rangle \otimes ... \otimes |B^n\rangle$. A register is* live *if for some $S \in \mathcal{F}$ the slots in $S$ are live. A signature on $m$ is a set $S \in \mathcal{F}$ with signatures $\sigma_j \leftarrow \mathsf{Sign}(B^j, |B^j\rangle, m)$, $j \in S$, accepted iff every $\sigma_j$ is accepted under $B^j$.*

**Proposition 30 (Multisig is proper).** *If $\Pi$ is proper, unforgeable and issuance-binding, so is $\Pi^{\mathcal{F}}$.*

So every construction in this paper applies to multisig bills verbatim. For $\mathcal{F} = \{S : |S| \geq k\}$ with $k > n/2$ this is the threshold coin of [14]; general intersecting families and the impossibility of 1-of-2, which would let each key spend separately, are from [16] (§5, §6.3), whose monotone interpreters our signature-set acceptance specialises. The components carry face value 0, so a graph mixing them with compound bills creates nothing. A slot can be lost without loss of funds as long as some $S \in \mathcal{F}$ survives, and a 2-of-3 bill with one slot held by a service provider gives the non-custodial second factor discussed there.

### 6.2 Spending Policies and Claim Predicates

Let each note datum $B$ optionally carry a *policy* $\text{pol}_B$, a predicate on its outgoing edges, and let each leaf payload optionally carry a *claim predicate* $\varphi$, so a leaf commits to $(B_i, \varphi_i)$ instead of $B_i$. An edge $e$ then carries, besides its certificate, a witness $\psi_e$, and is *admissible* if $\varphi_e(\psi_e) = 1$ and $\text{pol}_B(e, \psi_e) = 1$. Let $\mathsf{ProvVer}^{\Phi}$ be $\mathsf{ProvVer}$ with admissibility of every edge added to well-formedness.

**Lemma 31 (Filters).** *Theorem 25 and Theorem 37 hold with* $\mathsf{ProvVer}^{\Phi}$ *in place of* $\mathsf{ProvVer}$*, and so does Lemma 23 when* $c$ *is admissible.*

Admissibility is a per-edge condition, so it only shrinks the set of accepted graphs. A leaf whose predicate is never satisfied is never opened: its value is locked, which conservation allows.

*Hash-locked exchange.* Alice holds currency 1 and Bob currency 2, possibly under different mints. Alice samples $x$, sets $y = H(x)$, and pays Bob by an absolute split whose leaf for Bob carries $\varphi(\psi) = [H(\psi) = y]$. Bob checks everything but the predicate and pays Alice unconditionally; Alice checks and reveals $x$. This is the protocol of [16], and has its guarantee:

**Proposition 32 (Lock, not steal).** *Except with probability* $\mathrm{negl}(\lambda)$*: Bob's leaf is admissible only with a preimage of* $y$*, and Alice's bill, once it has signed, can be neither spent again nor deposited. Hence if Bob deviates, Alice's amount is locked but not taken; and if Alice deviates after being paid, she keeps Bob's payment only by forfeiting her own locked amount, so at the agreed rate she gains nothing.*

If Bob's leg is a Bitcoin hash-time-locked contract on the same $y$, Bob learns $x$ when Alice claims on chain and can refund after the timeout, so Bob's funds cannot be locked either; Alice's leaf has no clock, so hers still can.

*Restricted bills.* A parent mints, or pays into, a carrier whose policy admits an edge iff its target is in a fixed set $P$ or $\psi_e$ is the parent's signature on $(B, e)$. The child spends freely within $P$; anything else needs the parent. The deposit of Section 8 is an edge to $\mathrm{dest}$ for this purpose: the contract evaluates $\mathrm{pol}_B$ on it, so a restricted bill cannot leave its policy through settlement. This is the restricted account of [16]; here it applies to both kinds of split, and restrictions compose along a lineage because each note carries its own policy.

*Proof of reserves.* To show a verifier holding a challenge $r$ that she controls value $v$, the prover spends her bills into a fresh carrier with $\mathrm{aux} = r$ and sends the graph, or under Section 9 an argument whose statement includes $\mathrm{aux}$. The verifier checks the value and $\mathrm{aux}$; the signature binds $r$, so the proof cannot be replayed. This is the construction of [16].

### 6.3 Colored Coins

An issuer with a post-quantum signature key pair $(\mathrm{isk}, \mathrm{ivk})$ *colors* a carrier $B_0$ by publishing $\mathrm{Sig}_{\mathrm{isk}}(B_0)$, as in [16]. Ownership moves along remainder leaves: the *lineage* of $B_0$ in $G$ is the walk $B_0 \to B_1 \to \ldots$ that follows, at each absolute vertex, its remainder edge, and stops at the first vertex that is unspent, proportional, absolute without a remainder edge, or already visited. The *holder* is its last vertex if that vertex is unspent. Spending the coin is an absolute split whose fixed leaves make payments and whose remainder leaf names the next holder's carrier; this is Sattath's colored output script, with its forwarding of units beyond the listed ones.

**Proposition 33 (Unique holder).** *In a well-formed* $G$ *the lineage of a colored* $B_0$ *is unique and ends at no more than one unspent vertex. Except with probability* $\mathrm{negl}(\lambda)$*, for any well-formed* $G_1, G_2$ *output by* $\mathcal{B} \in \mathcal{A}$*, the lineages of* $B_0$ *in* $G_1$ *and* $G_2$ *agree up to the shorter of the two.*

To pay a dividend the issuer pays the *original* note $B_0$, which is a late arrival in the sense of Lemma 23.

**Theorem 34 (Dividends reach the holder).** *Let $G$ be funded, let the lineage of $B_0$ end at an unspent $B_k$, and let the issuer pay $u$ to $B_0$ by a fixed leaf $c$ such that $G \cup \{c\}$ is funded. Then $B_k$'s value rises by exactly $u$, and the value of every other vertex unspent in $G \cup \{c\}$ is unchanged.*

The current holder collects every dividend however many times the coin has moved; past holders, and everyone they paid by fixed leaves, collect nothing. As in [16], the behaviour comes from each holder forwarding through the remainder; what is new is the proof that a dividend reaches the holder exactly and nowhere else.

Proportional leaves give the other semantics, which is the right one for equity. Let a colored note also be split proportionally, and call its descendants along open edges its *shareholders*.

**Corollary 35 (Pro-rata dividends).** *Let $G$ be funded, let the issuer pay $u$ to $B_0$ by a fixed leaf $c$ with $G \cup \{c\}$ funded, and let the walks of open edges out of $B_0$ form a tree. Then each unspent shareholder $B$ receives $u \cdot \prod_{e \in p_B} \alpha_e$, for $p_B$ the path from $B_0$ to $B$, and these shares sum to at most $u$.*

Splitting a share is a stock split, and the leak of Fig. 1, which is wrong for a payment, is exactly the entitlement of a shareholder. A shareholder votes by spending its note with $\mathrm{aux} = (\mathrm{proposal}, \mathrm{vote})$, weighted by its share. As in [16], only the earliest vote along the path of open edges from a share's note counts, since the next holder can spend again, and a long random proposal number prevents voting in advance. Smart property, a lock that answers to whoever holds a coin, is a challenge signed into $\mathrm{aux}$.

## 7 Deferred Minting

Quantum memory is the scarcest resource in this paper, and for the foreseeable future it will be the scarcest resource in any deployment. Splitting is classical and costs nothing. Holding money is not: tokens live in memories that decohere quickly and stay small [39]. So we model a wallet as holding at most $M$ quantum bills and count carefully.

Splitting looks like it forces $M \geq 2$. To pay 5 out of a 10-unit bill $\mathfrak{B}_A$ to Bob's $\mathfrak{B}_B$, Alice has to point the change at a bill $\mathfrak{B}_c$ of her own, which means holding $|B_A\rangle$ and $|B_c\rangle$ at the same time. Sattath's division [16] and the budget signatures of [14] do hold several keys together. Doubling the hardest requirement in the system to make change is a bad trade.

Under Definition 4 the mint can do better. It publishes the carrier's classical half immediately and withholds the quantum half until Alice has spent. Certificates mention only classical data, so Alice's memory never exceeds one token, whatever she is doing.

**Theorem 36 (Memory optimality).** *Let $\Pi$ be proper with separable minting. For every $\ell$, Protocol 1 realises an $\ell$-way split at a peak, optimal quantum memory of $1$ for the payer. The same holds for absolute splits.*

Deferred minting is conservative as well. Carriers have $v(B_c) = 0$ and add no edges an ordinary split would not, so Theorem 25 applies verbatim — *provided* the mint

| | **Step** |
|---|---|
| 1. | Mint runs $\mathsf{Mint}_{\mathrm{cl}}(\mathrm{msk}, 0)$, publishing carrier data $B_c$ and keeping $\mathrm{aux}_c$. |
| 2. | Alice computes $(W, R) \leftarrow \mathsf{MST.Com}(\{(w_B, B_B), (W - w_B, B_c)\})$, signs $\sigma \leftarrow \mathsf{Sign}\big(B_A, \lvert B_A\rangle, t_{\mathrm{split}} \parallel W \parallel R\big)$ and hands $c_B$ to Bob, $c_c$ to the mint. |
| 3. | Mint checks $c_c$ against target $B_c$ and runs $\mathsf{Mint}_{\mathrm{q}}(\mathrm{msk}, \mathrm{aux}_c)$, delivering $\lvert B_c\rangle$. |

**Protocol 1.** Deferred minting of a proportional split. $w_B$ is the share Bob gets.

runs $\mathsf{Mint}_{\mathrm{q}}(\mathrm{msk}, \mathrm{aux}_c)$ at most once per $B_c$, and only against a valid certificate for it. The mint is trusted for liveness here.

Protocol 1 covers the case of a proportional split, but can readily be recast for absolute splits. Step 2 becomes: compute $((W, \rho), R) \leftarrow \mathsf{MST.Com}$ over the fixed leaf $(\tau_{\mathrm{fix}}, (W, 0), B_B)$ and the remainder leaf $(\tau_{\mathrm{rem}}, (0, 1), B_c)$; sign $\sigma \leftarrow \mathsf{Sign}(B_A, |B_A\rangle, t_{\mathrm{abs}} \parallel W \parallel 1 \parallel R)$; hand $c_B$ to Bob and $c_c$ to the mint. Nothing else changes.

Theorem 36 carries over word for word. Its proof uses separability and the fact that certificates mention nothing quantum, and neither of those cares which kind of split it is looking at.

## 8 Checkpointing

“Self-custodial in the strongest sense” is a good slogan. It is also a polite way of saying that loss is final. A bill that is stolen is gone; a bill whose qubits decohere is gone; there is no recovery procedure, no helpdesk and no insurer, because the value is bound to a physical object and that object no longer exists. People have lost fortunes this way in systems with far better recovery stories.

Add the growth problem from Section 5.2 and a note becomes a bad place to keep money indefinitely, however good it is at moving money. To solve this, we let a holder *checkpoint* a bill onto a blockchain. This is not a novel arrangement. It is the one everybody already uses: cash in the pocket for payments, a ledger somewhere else for storage, and a way to move between them. Coladangelo and Sattath [15] do this for lightning bolts minted against a contract deposit, and [16] moves value the other way, burning bitcoin to issue quantum accounts, noting that the return path of [15] would also apply to his payment schemes. We give the deposit for any proper scheme, at the value of an arbitrary provenance graph, and prove it sound across ledgers.

*Setting.* Fix a ledger with chain identifier $\mathrm{cid}$ running a stateful *smart contract* at $\mathrm{addr}$ that stores $\mathrm{mpk}$, a set $\mathrm{Spent}$ of note data and per-account balances, and evaluates the classical $\mathsf{VerCl}$, $\mathsf{SigVer}$ and $\mathsf{ProvVer}$; ledger integrity and liveness are assumed as usual [38, 40], and the mint plays no role.

*The protocol.* To *deposit*, the holder of a live bill $\mathfrak{B}$ with provenance graph $G$ computes $\sigma \leftarrow \mathsf{Sign}(B, |B\rangle, t_{\mathrm{burn}} \parallel \mathrm{cid} \parallel \mathrm{addr} \parallel \mathrm{dest})$, with $t_{\mathrm{burn}} \notin \{t_{\mathrm{split}}, t_{\mathrm{abs}}\}$ a fixed tag and $\mathrm{dest}$ the account to credit, and submits $(B, G, \sigma)$; the contract accepts iff $\mathsf{VerCl}(\mathrm{mpk}, B) = 1$, $\mathsf{ProvVer}(\mathrm{mpk}, G) = 1$, $B$ is an unspent vertex of $G$, $\mathsf{SigVer}$ accepts $\sigma$ under $B$, $B \notin \mathrm{Spent}$, and, if $B$ carries a policy, $\mathrm{pol}_B$ admits the deposit as an edge to dest; it then adds $B$ to Spent and credits $\mathsf{turn}_G(B)$ to dest.

**Theorem 37 (Settlement soundness).** *Let $\Pi$ be as in Theorem 25. Then no $\mathcal{B} \in \mathcal{A}$ can cause the total credit, at any point in time, to exceed the face value minted by then, across any number of ledgers and contracts running this protocol, except with probability $\mathrm{negl}(\lambda)$.*

Besides managing decoherence, the real utility of checkpointing lies in greatly simplifying the provenance graphs coming with a bill. A person holding a bill $B$ together with a provenance graph $G$ could burn the bill and ask the Mint to issue a new bill $B'$ of face value $\mathsf{turn}_{G(B)}$. In this case, all the value that $B$ inherited from $G$ has been transferred to $v(B')$, and $B'$ comes out “clean”, without a provenance graph attached to it. If $B$ carries a policy, the mint copies it into $B'$. In light of our discussion around Corollary 17, this makes provenance graphs computations more manageable.

Notice it also has a downside: The bill $B'$ is not exposed to any gain coming from late payments to $B$: a new edge attached to $G$ may result in $\mathsf{turn}_{G(B)}$ increasing, and this in turn could be passed on to any descendant of $B$ in $G$. If on the other hand $B$ is checkpointed and burned, this increased value does not reflect to $B'$.

This is a trade-off that can only be solved by common sense, expressed as a sensible personal money management policy. It makes sense to keep $G$ manageable in size, asking routinely for checkpoints, only when one is not expecting any upcoming payment.

## 9 Fungibility: Provenance-Hiding Transfers

Under split certificates of either kind, the graph attached to a bill grows without bound and records every note that ever fed the one you are holding. Think about what that means for the person you pay. They see where your money has been. So does everyone they pay, for ever.

And the failure mode is worse than embarrassment. Once any note can be censored, every descendant of it is marked, and whether a unit of currency is worth anything depends on where it has been.

Amos et al. [14] propose replacing a coin’s signature chain by a SNARK, zero-knowledge for anonymity, and Sattath [16] names NIZKs and ZK-SNARKs as the likely route to untraceability. We make this precise for provenance graphs. The fix is to send, in place of $G$, a proof that a valid $G$ exists. Call $\Pi$ *provenance-hiding* if transfers carry a NIZK argument of knowledge for $R_{\mathrm{prov}} = \{((\mathrm{mpk}, B, v), G) : \mathsf{ProvVer}(\mathrm{mpk}, G) = 1 \wedge B \text{ unspent} \wedge \mathsf{turn}_G(B) \geq v\}$, recipients accepting iff it verifies and the bill is live.

Soundness is inherited from knowledge soundness against $\mathcal{A}$, with extraction straight-line [41]: no-cloning bars rewinding an adversary whose registers must stay live. Extracted graphs union to a valid provenance graph except negligibly (cf. Theorem 37), stay unspent there by consumption, and extending a graph only increases turnovers by Lemma 23, while funding survives the union for the reason given in Theorem 37 — each absolute vertex of the union was already funded in whichever accepted graph carries its signature. So an adversary beating conservation with arguments beats Theorem 25 with graphs. Privacy is given by zero-knowledge:

**Definition 38 (History hiding).** *A provenance-hiding* $\Pi$ *is* history-hiding *if for every adversary in* $\mathcal{A}$ *outputting* $(\mathrm{mpk}, B, v)$ *with two witnesses* $G_0, G_1$*, the transfers carrying arguments for them are indistinguishable.*

Equal-valued histories of a note datum are then unlinkable, and the recipient cannot tell a laundered bill from a freshly minted one.

That is a weaker claim than it may sound, and weaker than Zerocash-style anonymity [42]. The value $v$ is in the clear, so the anonymity set is notes of the same value, and in a system where amounts are not uniform that set can be small. Mint traffic, liveness checks and timing can all relink from outside the protocol. Hiding amounts as well means committing to $v$ and restating Theorem 25 over commitments. We leave that for future work.

*Feasibility.* The argument system has to be post-quantum, which rules out most of what is deployed. Transparent hash-based [43, 44] and holographic [45, 46] constructions are the candidates.

The good news is that *settlement* needs only one argument, proved once, off chain, over all of $G$, at deposit time. Prover work is linear in the number $E$ of edges in the history; calldata and contract work are succinct; no recursion is required anywhere. This is buildable now, and it is all that Section 7 and Section 8 actually need.

Protocol 1 needs one small modification as well: Alice sends $B_c$ with a zero-knowledge argument of knowledge of a certificate valid for target $B_c$ with weight $w$, and the mint runs $\mathsf{Mint}_{\mathrm{q}}$ once per $B_c$ against one accepted argument. Otherwise the mint reads every certificate that passes through it, which would make it the best-informed party in the system.

*Constant-size transfers, and why we do not claim them.* Settlement is the easy case because the argument is proved once, over all of $G$. A *transfer* certificate of constant size is a different matter: the argument travelling with a note must not grow with the number of transfers, which forces every transfer to verify its parent's argument inside its own, as [14] anticipate — recursive composition, in the form of incrementally verifiable computation [47] or, since a provenance graph is a DAG rather than a chain, proof-carrying data [45, 48]. Three things stand in the way. First, zero knowledge is not free: folding and accumulation schemes are built for succinctness, and hiding has to be added and checked for each candidate. Second, recursively composable zero-knowledge schemes must be post-quantum. Straight-line extraction against a quantum prover is unsettled: WARP's extractor is straight-line in the classical random oracle model [49], and whether it survives the *quantum* model is, as far as we can tell, not established. Third, the oracle sits inside the circuit: Hall-Andersen and Nielsen show that incrementally verifiable computation with zero knowledge and incrementally supplied witnesses cannot be built from random oracles alone [50], which is precisely what hash-based recursion attempts. The landscape has improved — lattice-based folding in LatticeFold and LatticeFold+ [51, 52] and in Neo and SuperNeo [53, 54], hash-based accumulation with unbounded depth in Arc and WARP [49, 55] — but no candidate has been shown to clear all three bars, and for most of them nobody has tried the second. This costs less than it appears to: without recursion, provenance is still hidden at every hop, and the only thing that grows with $E$ is the prover's work. Recursion would also make late arrivals expensive, since a certificate landing deep in a chain forces re-proving the path to the head; by Theorem 27 a late arrival past a fixed leaf changes no value downstream, so under absolute splits that obligation stays inside the remainder lineage, with the party who benefits from it.

## 10 Conclusion

Once a note can sign one message, payments and contracts need no ledger [14, 16], and over any proper scheme divisibility, settlement, memory-bounded issuance and fungibility follow from collision resistance and one-shot signing alone, over any proper scheme: migrating to a fault-tolerant construction changes nothing above. Adding shares to amounts gives a value semantics in which late value goes to the right place, for payments and for equity.

As directions of future work, richer contracts than those of Section 6 are the natural next step, together with further exploring the interplay between quantum bills and blockchain. Indeed, we believe this to be a false rivalry: they serve different purposes, much as cash and banks do.

**Acknowledgements.** The author thanks Or Sattath for pointing out the overlap between an earlier version of this paper and [16], and Lev Stambler for many discussions on one-time memories.

**Disclosure of Interests.** The author has no competing interests to declare.

# A Proofs

Each proof is headed by the statement it establishes.

*Proof of Lemma 1.* If two accepted openings assign different labels to one position, a highest disagreement is not at the root, which both recompute as $(W, R)$; its parent's label is then agreed, and the two child labellings are distinct preimages of it, producing a collision. The leading symbol likewise stops a position serving as both leaf and node, and stops a leaf under one tag being reread under another. Up to a negligible event all accepted openings thus restrict one labelled tree whose internal weights are the sums of their children's. Let $S$ be the sum of the weights at a set of pairwise distinct opened leaves and $S'$ the sum over the remaining leaves of that tree, so $S + S' = W$; since $0 \leq S'$ and $+$ is monotone, $S = S + 0 \leq S + S' = W$. $\square$

*Proof of Lemma 8.* Split messages begin with $t_{\text{split}}$ or $t_{\text{abs}}$, so signatures of different kinds, or of one kind on different messages, are accepted pairs $(m_0, \sigma_0)$, $(m_1, \sigma_1)$ with $m_0 \neq m_1$ under one minted note datum, contradicting $1 \to 2$ unforgeability. $\square$

*Proof of Lemma 11.* For $B$ unspent there is nothing to prove. For $B$ proportional, the opened leaves lie at distinct positions, so Lemma 1 gives $\sum_e w_e \leq W_B$ and $\text{out}_B(t) = \left(\sum_e w_e/W_B\right)t \leq t$. For $B$ absolute, Lemma 1 over $\mathbb{N}^2$ gives $\left(\sum_e a_e, \sum_e r_e\right) \leq (W_B, \rho) \leq (W_B, 1)$ componentwise, where $r_e \in \{0, 1\}$ marks the remainder leaf. Hence

$$
\begin{aligned}
\text{out}_B(t) &= \left(\sum_e a_e\right) \min(1, t/W_B) + \left(\sum_e r_e\right)(t - W_B)^+ \\
&\leq W_B \min(1, t/W_B) + (t - W_B)^+ \\
&= \min(W_B, t) + (t - W_B)^+ = t,
\end{aligned}
\tag{10}
$$

with equality exactly when $\sum_e a_e = W_B$, which holds by construction, and $\sum_e r_e = 1$, which holds iff the remainder leaf is opened. For $W_B = 0$ the first term is $0$ by convention and the second is $t$. $\square$

*Proof of Lemma 14.* $t \mapsto (w/W)t$, $t \mapsto a \min(1, t/W)$ and $t \mapsto (t - W)^+$ are all non-decreasing and continuous on $[0, \infty]$, and $F$ is built from them by addition of finitely many terms, so $F$ is non-decreasing and preserves suprema of increasing chains. $[0, \infty]^G$ is a complete lattice, so Kleene's theorem applies. Finiteness of the iterates is induction on $k$: $F^k(0)$ is finite, $G$ is finite, and each $\pi_e$ maps finite arguments to finite values. $\square$

*Proof of Lemma 15.* Write $x_k = F^k(0)$, so that $x_k \uparrow \mathsf{turn}_G$ by Lemma 14, every $x_k$ being finite. Summing the definition of $F$ over all vertices and exchanging the order of summation — each edge $e : B \to B'$ contributes exactly once, regrouped from its target to its source —

$$
\begin{aligned}
\sum_{\substack{B \in G \\ \text{spent}}} x_k(B) + \sum_{\substack{B \in G \\ \text{unspent}}} x_k(B) &= \sum_{B \in G} x_k(B) \\
&= \sum_{B \in G} v(B) + \sum_{B \in G} \text{out}_B(x_{k-1}(B)) \\
&= \sum_{B \in G} v(B) + \sum_{\substack{B \in G \\ \text{spent}}} \text{out}_B(x_{k-1}(B)) + 0 \\
&\leq \sum_{B \in G} v(B) + \sum_{B \text{ spent}} x_{k-1}(B),
\end{aligned}
\tag{11}
$$

the inequality by Lemma 11. Subtracting $\sum_{B \text{ spent}} x_k(B)$, which is legitimate as every term is finite,

$$
\sum_{\substack{B \in G \\ \text{unspent}}} x_k(B) \leq \sum_{B \in G} v(B) + \sum_{B \text{ spent}} (x_{k-1}(B) - x_k(B)) \leq \sum_{B \in G} v(B), \tag{12}
$$

the last step because $x_{k-1} \leq x_k$. The bound is uniform in $k$, so monotone convergence gives the displayed inequality; a sum of non-negative terms bounded by a finite quantity has every term finite. $\square$

*Proof of Proposition 21.* Fundedness gives $\mathsf{turn}_G(B) \geq W_B$, so $\min(1, \mathsf{turn}_G(B)/W_B) = 1$ and $(\mathsf{turn}_G(B) - W_B)^+ = \mathsf{turn}_G(B) - W_B$; substituting these into the fixed point equation $\mathsf{turn}_G = F(\mathsf{turn}_G)$ gives the displayed system, read in $[0, \infty]$ — at a vertex of infinite turnover both sides are infinite and the equation says nothing. On $\text{Reach}_G$ it says everything: the system is *closed* there, since every open in-edge of a vertex of $\text{Reach}_G$ leaves a vertex of $\text{Reach}_G$ and the fixed leaves arriving from outside contribute the constants $a_e$ already recorded in $c$.

It remains to show that the restricted system is solvable, and uniquely so. To do so, we want to prove that every row of $M^k$ restricted to $\text{Reach}_G$ sums to strictly less than 1.

Write $r_k = M^k \mathbf{1}$ for the vector of row sums of $M^k$. At a proportional $B$ the opened leaves lie at distinct positions, so Lemma 1 gives $\sum_e w_e \leq W_B$ and the row sums to at most 1; at an absolute $B$ the fixed leaves contribute 0 and Lemma 1 over $\mathbb{N}^2$ bounds the remainder leaves by one; an unspent vertex has no out-edges. Restricting to $\text{Reach}_G$ only deletes entries, so these bounds survive. This means that $r_1 \leq \mathbf{1} = r_0$. $M \geq 0$ then implies that the $r_k$ are non-increasing, and $r_k \leq \mathbf{1}$ for $k \geq 1$. Let $U$ be the set of unspent vertexes of $G$ and, for $B \in \text{Reach}_G$, write $d(B)$ for the least length of a directed path of open edges from $B$ to $U$; such a path exists by definition of $\text{Reach}_G$, a shortest one repeats no vertex, so $d(B) \leq n - 1$ for $n = |\,\text{Reach}_G|$, and every vertex on it is again in $\text{Reach}_G$. We may therefore induct on $d(B)$ to prove

$$
r_k(B) < 1 \quad \text{for every } k \geq d(B) + 1. \tag{13}
$$

The base case $d(B) = 0$ means that $B$ is unspent, and so gives $r_k(B) = 0$ for $k \geq 1$.

For the induction case, pick a shortest open path out of $B$ and let $B'$ be its second vertex, so $d(B') = d(B) - 1$; put $\alpha = M_{B,B'}$, which is positive because the open edge from $B$ to $B'$ contributes to it. Expanding $r_k = M r_{k-1}$ along row $B$, splitting off the $B'$ term and bounding $r_{k-1} \leq 1$ elsewhere,

$$
\begin{aligned}
r_k(B) &= \sum_{B''} M_{B,B''}\, r_{k-1}(B'') \\
&\leq \sum_{B'' \neq B'} M_{B,B''} + \alpha\, r_{k-1}(B') \\
&\leq (1 - \alpha) + \alpha\, r_{k-1}(B'),
\end{aligned}
\tag{14}
$$

the last step because the row sums to at most 1. For $k \geq d(B) + 1$ we have $k - 1 \geq d(B') + 1$, so the induction hypothesis gives $r_{k-1}(B') < 1$ and the right-hand side, a convex combination of $r_{k-1}(B')$ and 1 with weight $\alpha > 0$ on the former, is strictly below 1. This is where openness is needed: at $\alpha = 0$ the bound degenerates to $r_k(B) \leq 1$.

Now Equation 13 holds at every $B$ with its own threshold, and $d(B) + 1 \leq n$ aligns them: since the $r_k$ are non-increasing, $r_n(B) \leq r_{d(B)+1}(B) < 1$ throughout $\mathrm{Reach}_G$, which is finite, so the maximum is attained and $r_n \leq 1 - \varepsilon$ for some $\varepsilon > 0$. For a non-negative matrix the largest row sum is the induced norm $\|\cdot\|_\infty$, so $\|M^n\|_\infty \leq 1 - \varepsilon$ and $\left\|M^k\right\|_\infty \to 0$. Then the spectral radius of $M$ is below 1, hence 1 cannot be an eigenvalue of $M^{\mathsf{T}}$ and $I - M^{\mathsf{T}}$ is invertible, with inverse the convergent Neumann series $\sum_{k \geq 0} \left(M^{\mathsf{T}}\right)^k$. Finally $\left(M_{B,B}\right)^k \leq \left(M^k\right)_{B,B} \to 0$ forces $M_{B,B} < 1$: the right-hand side sums non-negative contributions over all closed walks of length $k$ at $B$, one of which runs around the self-loop $k$ times and contributes the left-hand side alone.

For finiteness, bound $F$ above on $\mathrm{Reach}_G$ by the affine map $\hat{F}(x) = \hat{v} + M^{\mathsf{T}} x$ with $\hat{v}(B') = v(B') + \sum_{e:B \to B', \text{fixed}} a_e$: indeed $a_e \min(1, t/W_B) \leq a_e$ whatever the payer is worth, and $(t - W_B)^+ \leq t$. The restriction is legitimate because every *open* in-edge of a vertex of $\mathrm{Reach}_G$ leaves a vertex of $\mathrm{Reach}_G$, while the fixed leaves arriving from outside contribute only the constants $a_e$. Then $\mathrm{lfp}\, \hat{F} = \sum_{k \geq 0} \left(M^{\mathsf{T}}\right)^k \hat{v}$ converges, and monotonicity of the least fixed point in the operator gives $\mathsf{turn}_G \leq \mathrm{lfp}\, \hat{F} < \infty$ on $\mathrm{Reach}_G$.

Finally, $I - M^{\mathsf{T}}$ is invertible on $\mathrm{Reach}_G$ and the turnovers there are finite, so $\mathsf{turn}_G$ is the unique solution of the system on $\mathrm{Reach}_G$. $\square$

*Proof of Lemma 23.* Every well-formedness clause is a per-vertex check, a per-edge check of a certificate against *its target*, or a constraint on the edges *leaving* a vertex. None constrains the in-edges of a vertex and none refers to the order or time in which edges were produced, so the only clause $c$ could violate is the one at $B_A$, which the hypothesis supplies. For the turnovers, adding an edge adds a non-negative term to $F$ at one vertex, so the operator increases pointwise; the least fixed point is monotone in the operator, whence $\mathsf{turn}_{G \cup \{c\}} \geq \mathsf{turn}_G$. Fundedness is a family of inequalities $\mathsf{turn}(B) \geq W_B$, one per absolute vertex, whose right-hand sides are fixed by the signatures carried by that vertex's out-edges. Raising turnovers preserves every inequality already present in $G$; what it cannot do is discharge a *new* one, and $c$ contributes a new one exactly when it makes a previously unspent $B_A$ absolute. That case is the added hypothesis, and it is the only one: if $c$ is proportional it adds no inequality at all, and if $B_A$ is already spent in $G$ then the hypothesis on its out-edges forces $c$ to carry the signature already there, hence the same root and the same $W_{B_A}$, so the inequality is the one that held in $G$ and monotonicity carries it over. $\square$

*Proof of Theorem 25.* Condition on the complement of four events, each negligible by a direct reduction: (a) a vertex of $G$ was never minted (issuance-binding); (b) a note datum occurs more often among the live $\mathfrak{B}_j$ than it was minted — with fresh serials, more than once; (c) some live $B_j$ is spent and $\mathcal{B}$ outputs both a live register for $B_j$ and, inside $G$, an accepted split signature by it (consumption); (d) the out-edges of some vertex, at distinct positions under one root, carry weights not bounded by that root's weight (Lemma 1, over $\mathbb{N}$ at a proportional vertex and over $\mathbb{N}^2$ at an absolute one). Clause (ii) is immediate from (a), (b) and (c), and (d) is exactly the hypothesis of Lemma 11 and hence of Lemma 15.

For (i), Lemma 15 gives $\sum_{B \text{ unspent}} \mathsf{turn}_G(B) \leq \sum_{B' \in G} v(B')$ on the nose. By (a) and serial freshness the vertices of $G$ are distinct issued note data, so their face values sum to at most $V$. $\square$

*Proof of Theorem 27.* $G'$ is funded by Lemma 23, so by Proposition 21 no clamp is active on either graph and both turnover vectors solve their affine systems. Let $M$ and $c_G$ be the matrix and constant of $G$, as in Proposition 21, and note that $G'$ differs from $G$ by the single edge $c$: its matrix is $M$ with $\alpha_c$ added at $(B_A, B_0)$, and its constant is $c_G$ with $a_c$ added at $B_0$ if $c$ opens a fixed leaf. In every case the two extra terms combine to $\pi_c(\mathsf{turn}_{G'}(B_A)) = u$ at $B_0$, so

$$\mathsf{turn}_{G'} = c_G + u\, e_{B_0} + M^{\mathsf{T}} \mathsf{turn}_{G'}, \qquad \mathsf{turn}_G = c_G + M^{\mathsf{T}} \mathsf{turn}_G. \tag{15}$$

This is where $u$ having been defined through $\mathsf{turn}_{G'}$ earns its keep: any feedback from $B_0$ back into $B_A$ is already accounted for inside $u$, so the displayed system is exact and not merely a first-order approximation. Both vectors are finite on $\text{Reach}_G$, and this is the only place the hypothesis on $u$ is used. Let $\hat{F}(x) = \hat{v} + M^{\mathsf{T}} x$ be the affine map dominating $F$ on $\text{Reach}_G$ built in the proof of Proposition 21, and put $s = \sum_{k \geq 0} \left(M^{\mathsf{T}}\right)^k \left(\hat{v} + u\, e_{B_0}\right)$, which converges there because its constant is finite. Write $F'$ for the map of Definition 13 on $G'$ and $t_k = (F')^k(0)$. Every edge of $G$ is dominated exactly as in Proposition 21, while the new edge contributes $\pi_c(t_k(B_A)) \leq \pi_c(\mathsf{turn}_{G'}(B_A)) = u$ by monotonicity of $\pi_c$ and $t_k \leq \mathsf{turn}_{G'}$, so on $\text{Reach}_G$

$$t_{k+1} = F'(t_k) \leq \hat{F}(t_k) + u\, e_{B_0}, \tag{16}$$

and induction on $k$ gives $t_k \le s$ there — legitimately restricted, since every open in-edge of a vertex of $\mathrm{Reach}_G$ leaves a vertex of $\mathrm{Reach}_G$ and the fixed leaves arriving from outside sit in $\hat{v}$. Hence $\mathsf{turn}_{G'} = \sup_k t_k \le s < \infty$ on $\mathrm{Reach}_G$, and $\mathsf{turn}_G \le \mathsf{turn}_{G'}$ by Lemma 23. Subtracting, $\delta = \mathsf{turn}_{G'} - \mathsf{turn}_G$ satisfies $\delta = u\, e_{B_0} + M^{\mathsf{T}} \delta$, and since $M^k \to 0$ on $\mathrm{Reach}_G$ (Proposition 21) the unique solution there is $\delta = \sum_{k \ge 0} \left(M^{\mathsf{T}}\right)^k u\, e_{B_0}$. The restriction costs nothing: an open walk into a vertex of $\mathrm{Reach}_G$ starts in $\mathrm{Reach}_G$, so no walk counted by the formula has been dropped. The $k$-th term collects the walks of length $k$ in $G$ from $B_0$, each weighted by the product of its coefficients. A walk crossing a fixed leaf has $\alpha_e = 0$ and contributes nothing, so if every walk from $B_0$ to $B$ crosses one, $\delta(B) = 0$. □

*Proof of Theorem 36.* By separability the mint runs $\mathsf{Mint}_{\mathrm{cl}}$ for every carrier without touching a quantum register, so all $\ell$ target note data exist classically while the payer holds only the token she is about to spend, and certificates mention nothing quantum. Signing consumes that token; each carrier token is minted afterwards, on demand, into a free register. The lower bound is immediate, if unsurprising, as $\mathsf{Sign}$ takes the spent bill's token as input. □

*Proof of Theorem 37.* On a fixed contract $\mathrm{Spent}$ makes each note datum creditable once. Crediting the same $B$ twice needs accepted signatures on messages differing in $\mathrm{cid}$ or $\mathrm{addr}$, and crediting a $B$ shown spent in an accepted graph needs a burn and a split signature, distinct by the tags — $t_{\mathrm{burn}}$, $t_{\mathrm{split}}$ and $t_{\mathrm{abs}}$ are pairwise distinct, so this holds for splits of either kind: either breaks $1 \to 2$ unforgeability. So the credited note data are, except negligibly, distinct and unspent in the union $G^*$ of the graphs accepted by then, itself well-formed: disagreeing split signatures on a shared vertex break $1 \to 2$ unforgeability, by Lemma 8 now also across the two kinds, and duplicated positions with different openings yield collisions. By Lemma 23 turnovers only rise under extension, so each credit $\mathsf{turn}_G(B) \le \mathsf{turn}_{G^*}(B)$. And $G^*$ is funded: every absolute vertex $B$ of $G^*$ carries its signature — the same one in every accepted graph holding an out-edge of $B$, by the well-formedness of $G^*$ just argued — in some accepted $G_i$, which was funded by $\mathsf{ProvVer}$, so $\mathsf{turn}_{G_i}(B) \ge W_B$ and monotonicity lifts this to $G^*$. The funding family grows under the union, but each inequality it gains arrives already satisfied. Clause (i) on $G^*$ bounds the total by the face value minted by then. □

*Proof of Proposition 30.* Each claim reduces to the same claim for one slot, using that any two sets of $\mathcal{F}$ meet. $1 \to 2$*:* accepted $(S, m)$ and $(S', m')$ with $m \ne m'$ under one $B$ give, for $j \in S \cap S'$, accepted signatures on $m$ and $m'$ under the minted $B^j$. *Consumption:* an accepted $(S, m)$ and a register live through $S'$ give, for $j \in S \cap S'$, an accepted signature under $B^j$ and a live register for $B^j$. *Unforgeability:* two simultaneously live registers for $B$, live through $S$ and $S'$, contain two live registers for $B^j$, $j \in S \cap S'$, while $B^j$ was minted once; a compound $B$ never minted either has a slot never minted or carries a forged mint signature. *Issuance-binding* is the mint signature on the tuple. Correctness and the budget $\Gamma$ are inherited slotwise. This is the argument of [16], specialised to signature sets. □

*Proof of Lemma 31.* $\mathsf{ProvVer}^{\Phi}(G) = 1$ implies $\mathsf{ProvVer}(G) = 1$, so Theorem 25 applies as stated. In Lemma 23, admissibility of the old edges is unchanged and that of $c$ is a hypothesis. In Theorem 37, the union of admissible graphs consists of admissible edges, since admissibility depends only on the edge, its witness and its payer's note data; the rest of that proof is unchanged. $\square$

*Proof of Proposition 32.* Bob's edge is admissible only with $\psi$ satisfying $H(\psi) = y$; producing one without $x$ breaks preimage resistance. After signing, Alice's bill is consumed and its kind and root are fixed (Lemma 8), so no second spend or deposit of it is accepted. If Bob aborts before paying, Alice's amount is locked in a leaf nobody can open, and Bob has gained nothing. If Alice aborts after being paid, Bob's payment to her stands, and her own amount stays locked in Bob's leaf, so she gains at most what Bob paid her and loses what she locked. Conservation (Theorem 25, Lemma 31) holds throughout. $\square$

*Proof of Proposition 33.* In a well-formed $G$ a spent vertex carries one signature, and at an absolute vertex Lemma 1 over $\mathbb{N}^2$ allows at most one opened remainder leaf, so each step of the lineage is determined and the walk is unique; it stops at its last vertex, so at most one holder. For two graphs, suppose the lineages first differ after a common vertex $B_j$. Either $B_j$ carries different split signatures in $G_1$ and $G_2$, which breaks $1 \to 2$ unforgeability (Lemma 8), or one signature with remainder openings naming different targets, at one position, which yields a collision, or at two positions, which contradicts $\rho \leq 1$ by Lemma 1. $\square$

*Proof of Theorem 34.* $c$ opens a fixed leaf, so $u = a_c$ is finite, and Theorem 27 applies with $B_0$ as target. A walk out of $B_0$ with non-zero coefficient product uses only open edges. Every lineage vertex before $B_k$ is absolute, and its only open out-edge is its remainder edge, with $\alpha = 1$; $B_k$ is unspent and has no out-edges. So the only such walks are the prefixes of the lineage, each with product 1, and the change in turnover is $u$ at each lineage vertex and 0 elsewhere. Unspent vertices lie in $\mathrm{Reach}_G$, and the only unspent lineage vertex is $B_k$. $\square$

*Proof of Corollary 35.* By Theorem 27 the change at an unspent $B$ is $u$ times the sum, over walks from $B_0$ to $B$, of the products of their coefficients; walks through a fixed leaf contribute 0, and the open walks form a tree, so there is one walk, $p_B$. Row sums of $M$ are at most 1 (Proposition 21), so the products along the paths to the leaves of a tree sum to at most 1, by induction on its height. $\square$